\documentclass[pdflatex,sn-nature]{sn-jnl}
\usepackage{graphicx,amsmath,booktabs,xcolor}
\newcommand{\PaperTitle}{Methane traces the orbit of a cold companion to a magnetic white dwarf}
\hypersetup{pdftitle={\PaperTitle},pdfauthor={Rui Li, Liqing Chen, Hui Li, Xu Huang, Kang Jiao and Liang Gao},hidelinks}
\providecommand{\aap}{Astron. Astrophys.}
\providecommand{\aj}{Astron. J.}
\providecommand{\apj}{Astrophys. J.}
\providecommand{\apjl}{Astrophys. J. Lett.}
\providecommand{\apjs}{Astrophys. J. Suppl. Ser.}
\providecommand{\mnras}{Mon. Not. R. Astron. Soc.}
\providecommand{\nat}{Nature}
\providecommand{\pasp}{Publ. Astron. Soc. Pac.}
\providecommand{\icarus}{Icarus}

\begin{document}
\title{\PaperTitle}
\author[1]{\fnm{Rui} \sur{Li}}
\author[1]{\fnm{Liqing} \sur{Chen}}
\author[1]{\fnm{Hui} \sur{Li}}
\author[1]{\fnm{Xu} \sur{Huang}}
\author[1]{\fnm{Kang} \sur{Jiao}}
\author[1,2]{\fnm{Liang} \sur{Gao}}
\affil[1]{\orgdiv{Institute for Astrophysics, School of Physics},
  \orgname{Zhengzhou University},
  \orgaddress{\city{Zhengzhou}, \postcode{450001}, \country{China}}}
\affil[2]{\orgdiv{School of Physics and Astronomy},
  \orgname{Beijing Normal University},
  \orgaddress{\city{Beijing}~\postcode{100875}, \country{China}}}

\abstract{{\unboldmath Light from a magnetic white dwarf and its accretion flow can mask methane absorption from a cool companion. Using time-resolved spectra from the James Webb Space Telescope, we tracked methane absorption at $3.82$--$4.13\,\mu\mathrm{m}$ throughout the two-hour orbit of ZTF J0146+4914. Methane and carbon monoxide (CO) have consistent radial-velocity semi-amplitudes of $367\pm10$ and $373\pm10\,\mathrm{km\,s^{-1}}$, respectively. The CO velocity curve also predicted methane velocities in spectra excluded from the fit. The root-mean-square difference between predicted and measured velocities was $12.6\,\mathrm{km\,s^{-1}}$. In all ten exposures, the curve correctly predicted whether the methane velocity rose or fell over $11.6\,\mathrm{min}$. This shared motion links both molecules to the companion. We tested whether warmer and cooler regions, each in local chemical equilibrium, could explain both bands. For the adopted white dwarf spectra and irradiation budgets, no equilibrium mixture in our grid satisfied all the infrared flux limits. Even without these limits or additional velocity criteria, the band shapes and relative strengths favoured disequilibrium in all 24 matched comparisons. Orbital spectroscopy thus allows us to test chemical equilibrium in the atmospheres of irradiated companions to accreting white dwarfs, even when their infrared continua are difficult to isolate.}}

\maketitle
\raggedbottom

\noindent A low-mass star can evolve into a substellar object through sustained mass transfer to a white dwarf~\cite{1999MNRAS.309.1034K,2011ApJS..194...28K}.
In cataclysmic variables with initially unevolved, hydrogen-rich donors, the orbital period typically decreases to a minimum and then increases as mass loss continues~\cite{2011ApJS..194...28K}.
Systems that have evolved past the period minimum are known as period bouncers.
Their donors can cool to effective temperatures~\cite{2011ApJS..194...28K} comparable to those of isolated T dwarfs~\cite{2012ApJ...760..151S}.
Irradiation by the white dwarf can produce a day--night temperature contrast on the donor~\cite{2016Natur.533..366H}.
The relative contributions of warmer and cooler regions to the observed spectrum can therefore vary with orbital phase~\cite{2026ApJ..1009..177B}.

Methane (CH$_4$) absorption is prominent in the infrared spectra of isolated T dwarfs~\cite{2012ApJ...760..151S} but can be difficult to detect in faint donors.
Light from the white dwarf can dilute the absorption~\cite{2011ApJS..194...28K}.
In magnetic systems, variable cyclotron emission from the accretion flow can further mask the absorption~\cite{2008ApJ...672..531C,2015ApJS..219...32H}.
Orbital Doppler shifts help identify spectral features that move with the donor even when its continuum is difficult to isolate~\cite{2016Natur.533..366H,2012Natur.486..502B}.
We can then use the relative strengths of the CH$_4$ and carbon monoxide (CO) absorption bands to test for chemical equilibrium.
At fixed pressure and elemental composition, chemical equilibrium increasingly favours CH$_4$ over CO as a hydrogen-rich atmosphere cools~\cite{2002Icar..155..393L}.
Yet some T dwarfs show stronger CO absorption than equilibrium models predict~\cite{1997ApJ...489L..87N,2010ApJ...722..682Y}.
Vertical mixing can transport CO from deeper, hotter layers to the photosphere faster than CO is converted into CH$_4$~\cite{2011ApJ...738...72V,2024ApJ...963...73M}.
On an irradiated donor, however, much of the CO absorption could come from warmer regions and much of the CH$_4$ absorption from cooler regions~\cite{2016ApJ...829...52F,2026ApJ..1009..177B}.
Could a mixture of such regions explain both bands if each region is in chemical equilibrium?

Here we detect methane absorption features from the cool companion in ZTF J014635.73+491443.0 (hereafter ZTF J0146+4914) and track their Doppler shifts throughout the orbit.
Optical observations revealed a 2.057-h photometric modulation~\cite{2021ApJ...912..125G} and circularly polarised cyclotron emission from accretion onto a magnetic white dwarf~\cite{2022MNRAS.513.3858H}.
The companion may have formed as a brown dwarf or lost enough mass to fall below the hydrogen-burning limit~\cite{2025A&A...696A.242V}.
Photometry in the WISE W1 and W2 bands was consistent with an irradiated late-T companion~\cite{2022MNRAS.513.3858H}, but the white dwarf alone could also explain both fluxes~\cite{2025MNRAS.540..633C}.
Time-resolved spectra from the James Webb Space Telescope (JWST) span more than one orbit.
These spectra allow us to test whether CH$_4$ absorption at $3.82$--$4.13\,\mu\mathrm{m}$ follows the motion traced independently by CO.
We then compare equilibrium and disequilibrium models using the molecular absorption features and infrared flux limits.
In both cases, we allow the temperature to vary across the companion's surface.

\section*{Results}
\subsection*{Orbital variations in the infrared spectrum}

\begin{figure}[htbp]
\centering
\includegraphics[width=\linewidth]{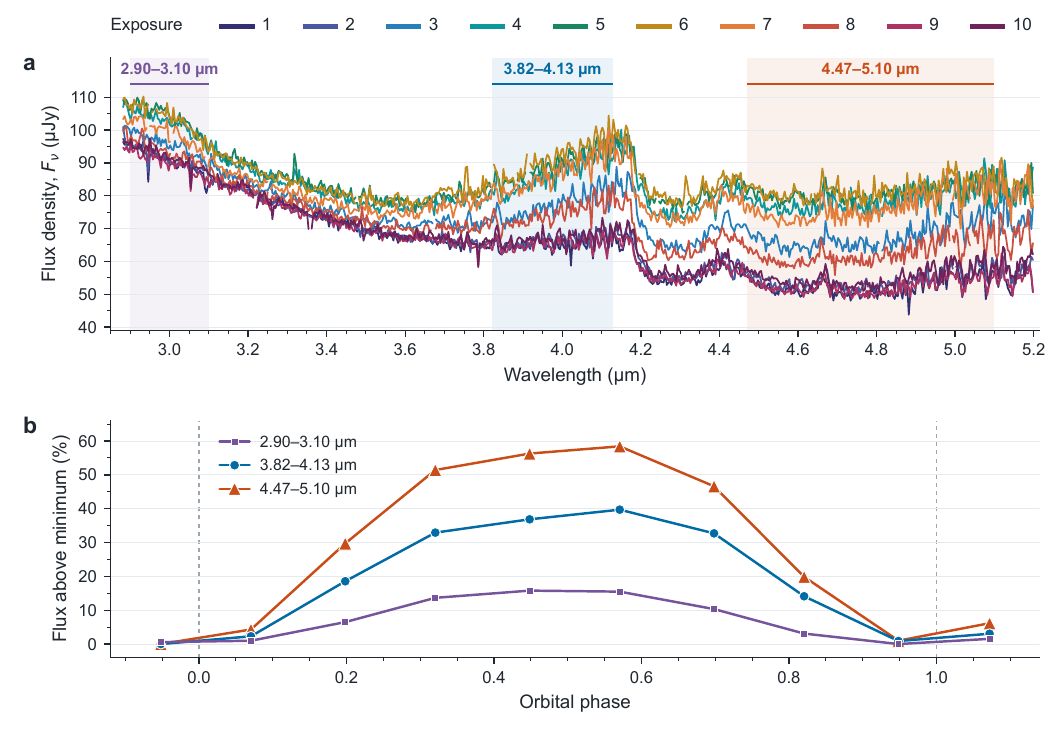}
\caption{\textbf{The fractional amplitude of the orbital modulation increases with wavelength in ZTF J0146+4914.}
\textbf{a}, Ten JWST/NIRSpec spectra on a common flux density scale, with colours identifying the exposures in chronological order. For display, we plot the median flux density of the unmasked samples in each \mbox{$0.004$-$\mu\mathrm{m}$} bin.
\textbf{b}, Light curves for the three wavelength intervals shaded in \textbf{a}. For each exposure, we measured the median flux density in each interval directly from the unbinned spectra. Each light curve shows the percentage increase relative to the lowest median flux density measured in that interval over the ten exposures. Points mark exposure midpoints and lines connect consecutive exposures. Vertical dashed lines mark successive maxima of the fundamental Fourier component of the ZTF $r$-band light curve (phases 0 and 1).}
\label{fig:orbital-variations}
\end{figure}

In ZTF J0146+4914, the fractional modulation of the infrared flux density increases with wavelength across the three intervals shown in Fig.~\ref{fig:orbital-variations}a.
We analysed ten archival exposures taken with JWST's Near-Infrared Spectrograph (NIRSpec) on 7 December 2025 (GO 9294, PI T.~Cunningham).
The G395M/F290LP configuration covers a nominal wavelength range of $2.88$--$5.20\,\mu\mathrm{m}$ at a resolving power of $R\simeq1{,}000$~\cite{2022A&A...661A..80J}.
Each exposure comprised five integrations (50 in total).
The observations spanned 153.3\,min, or 1.24 cycles of the 2.057-h photometric modulation~\cite{2021ApJ...912..125G}.
We measured the median flux density in each interval for every exposure.
The highest median exceeded the lowest by approximately 16\% at $2.90$--$3.10\,\mu\mathrm{m}$, 40\% at $3.82$--$4.13\,\mu\mathrm{m}$ and 58\% at $4.47$--$5.10\,\mu\mathrm{m}$ (Fig.~\ref{fig:orbital-variations}b).
All three light curves reached their highest observed values near photometric phase 0.5.
Two pairs of exposures were separated by about one cycle (1 and 9, and 2 and 10).
In both pairs, the medians agreed to within 2\% in each interval.

Fine spectral features shifted with orbital phase in the two longer-wavelength intervals.
To measure these shifts without molecular templates, we cross-correlated pairs of high-pass-filtered spectra in each interval.
The cross-correlations peaked at zero shift on the native wavelength grid for both pairs separated by about one cycle.
In each of the six pairs separated by about half a cycle, the features in the two intervals shifted in the same direction.
We therefore tested whether these features followed the same radial-velocity curve.

\subsection*{Methane follows the orbital motion traced by carbon monoxide}

\begin{figure}[!htbp]
\centering
\includegraphics[width=\linewidth]{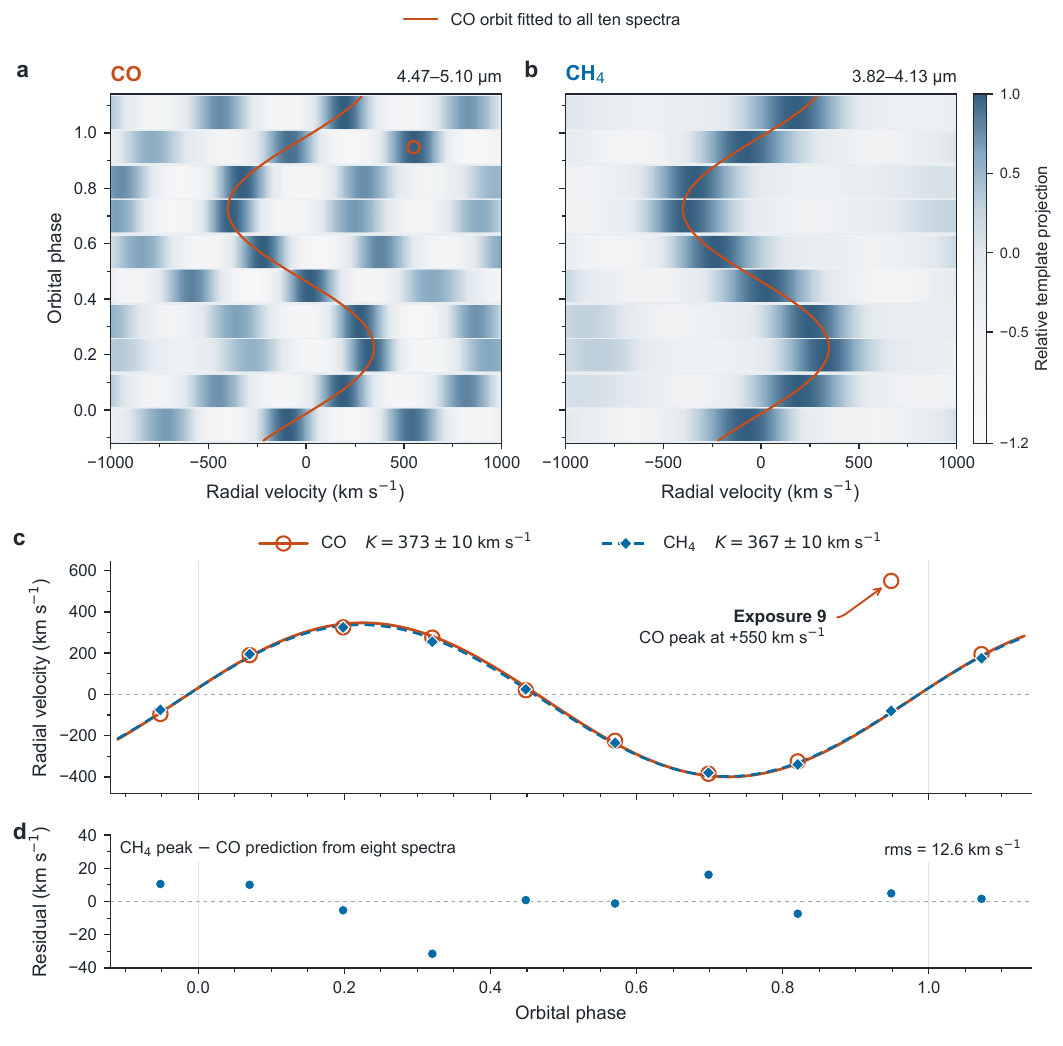}
\caption{\textbf{Methane absorption follows the orbital motion traced by carbon monoxide.}
\textbf{a,b}, Projections of the observed spectra onto Doppler-shifted CO (\textbf{a}) and CH$_4$ (\textbf{b}) templates as functions of trial radial velocity and orbital phase. Phases are defined as in Fig.~\ref{fig:orbital-variations}b. Each row spans the phases covered by one exposure and is normalised to its maximum projection. The orange curve in both panels shows the CO radial-velocity fit to all ten spectra. The open circle in \textbf{a} marks the strongest CO peak in exposure 9, at $+550\,\mathrm{km\,s^{-1}}$.
\textbf{c}, Symbols show the velocities of the strongest projection peaks at the exposure midpoints. The solid orange and dashed blue curves show independent orbital fits directly to the CO and CH$_4$ spectra, respectively. Both fits account for orbital smearing and use all ten spectra, including exposure 9. Uncertainties in the semi-amplitudes $K$ are paired jackknife standard errors, obtained by omitting both exposures at each nod position in turn.
\textbf{d}, We withheld the two exposures at each nod position in turn and fitted the CO velocity curve to the remaining eight spectra. Each point shows the measured CH$_4$ velocity minus the exposure-averaged CO prediction. CH$_4$ velocities come from the highest cross-correlation peak using all valid channels in each withheld spectrum, whereas \textbf{c} uses channels common to all ten spectra. The root-mean-square residual is $12.6\,\mathrm{km\,s^{-1}}$.}
\label{fig:molecular-velocities}
\end{figure}

Independent fits to the CH$_4$ and CO bands yielded consistent radial-velocity semi-amplitudes and orbital phases.
To trace the velocity shifts, we projected the spectra onto Doppler-shifted templates for CO~\cite{2015ApJS..216...15L} at $4.47$--$5.10\,\mu\mathrm{m}$ and CH$_4$~\cite{2024MNRAS.528.3719Y} at $3.82$--$4.13\,\mu\mathrm{m}$ (Fig.~\ref{fig:molecular-velocities}a,b).
In nine exposures, the strongest CO and CH$_4$ projection peaks differed in velocity by at most $20\,\mathrm{km\,s^{-1}}$.
In exposure 9, the CO peak lay at $+550\,\mathrm{km\,s^{-1}}$ and the CH$_4$ peak at $-80\,\mathrm{km\,s^{-1}}$.
For each molecule, we fitted a sinusoidal velocity curve directly to all ten spectra, including exposure 9.
In both fits, we fixed the period at the value derived from ZTF $r$-band photometry and accounted for spectral smearing caused by orbital motion during each exposure.
The semi-amplitudes were $373\pm10\,\mathrm{km\,s^{-1}}$ for CO and $367\pm10\,\mathrm{km\,s^{-1}}$ for CH$_4$ (Fig.~\ref{fig:molecular-velocities}c).
The differences in semi-amplitude and phase (CH$_4$ minus CO) were $\Delta K=-5.9\pm8.8\,\mathrm{km\,s^{-1}}$ and $\Delta\phi=-0.0020\pm0.0037$ orbital cycles, respectively.

We next tested whether the CO velocity curve could predict CH$_4$ velocities in withheld spectra.
This visit comprised five exposure pairs, one per nod position along the slit.
Withholding each pair in turn, we fitted the CO curve to the other eight spectra at the fixed photometric period.
In each withheld spectrum, we independently measured the CH$_4$ velocity from the highest cross-correlation peak over the full velocity grid.
Across all ten exposures, the root-mean-square difference between these measurements and the exposure-averaged CO predictions was $12.6\,\mathrm{km\,s^{-1}}$ (Fig.~\ref{fig:molecular-velocities}d).
We compared three CH$_4$ templates that followed the predicted CO motion, remained stationary or moved in antiphase with CO.
In all five trials, the co-moving template gave the smallest sum of squared residuals for the withheld pair.

We tested whether other molecules could explain the moving absorption at $3.82$--$4.13\,\mu\mathrm{m}$.
For each withheld exposure pair, we also excluded one of six wavelength segments defined in the CO rest frame.
We fitted the templates to the remaining data and predicted the absorption in that segment of both withheld spectra.
Across all 30 combinations of pairs and segments, adding CH$_4$ to the seven-molecule model reduced the sum of squared prediction errors by 44\%.
Summed over segments, the squared prediction errors decreased for all five pairs.
Summed over pairs, they decreased for five of six segments.
CH$_4$ alone predicted the absorption about as well as the full model.
Our identification of CH$_4$ moving with CO therefore rests on the $3.82$--$4.13\,\mu\mathrm{m}$ features.
The $3.3\,\mu\mathrm{m}$ CH$_4$ fundamental band~\cite{2012ApJ...760..151S} provided no independent confirmation of the motion.

We also traced CH$_4$ motion within individual exposures using all 50 integrations at $3.82$--$4.13\,\mu\mathrm{m}$.
We measured the velocity change between the midpoints of the first and last integrations, 11.6\,min apart.
For each withheld pair, we predicted these changes from the CO fit to the other eight spectra.
Measured changes ranged from $-220$ to $+180\,\mathrm{km\,s^{-1}}$, compared with predictions of $-215$ to $+214\,\mathrm{km\,s^{-1}}$.
All ten changes agreed in sign with the CO predictions, but eight were smaller in magnitude.
The interval between the 16th and 84th bootstrap percentiles included zero only in exposure 3 ($-5$ to $+40\,\mathrm{km\,s^{-1}}$).
Within each exposure, we subtracted the mean spectrum from the five observed spectra and the mean template from the Doppler-shifted CH$_4$ templates.
Reversing the predicted time order of the templates worsened the match in all ten exposures.
These Doppler shifts, measured both over the orbit and within individual exposures, link the CH$_4$ absorption to the cool companion.

\subsection*{Constraints on the infrared spectrum of the companion}

\begin{figure}[!htbp]
\centering
\includegraphics[width=\linewidth]{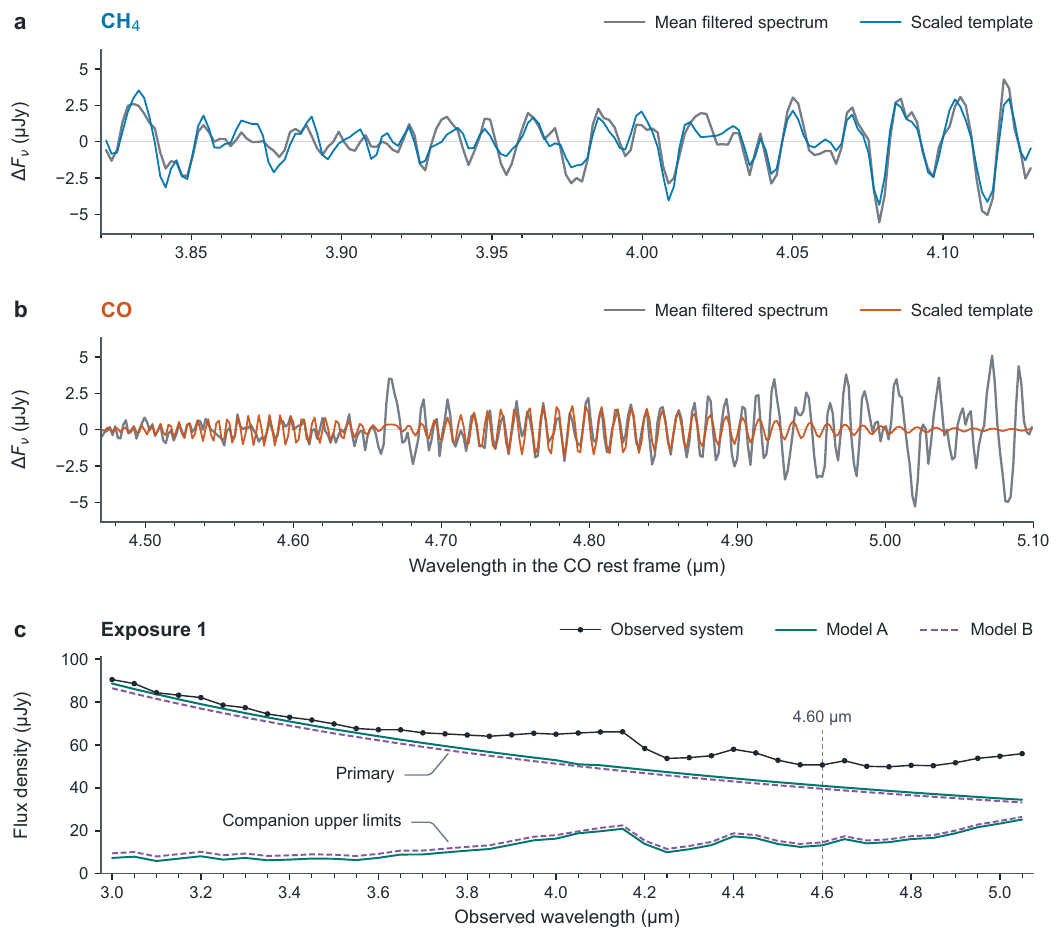}
\caption{\textbf{Molecular absorption and upper limits on the companion's infrared flux density.}
\textbf{a,b}, Mean high-pass-filtered flux density residuals $\Delta F_\nu$ (grey) in the CO rest frame, overlaid with CH$_4$ (blue, \textbf{a}) and CO (orange, \textbf{b}) templates. We shifted each of the ten spectra using the exposure-averaged velocity from the CO orbital fit in Fig.~\ref{fig:molecular-velocities}c before averaging the spectra. Both templates account for orbital smearing. For visual comparison, we fitted a single non-negative scale factor to each template over the full wavelength range shown, keeping the CO velocity curve fixed.
\textbf{c}, Black points show the unfiltered system spectrum from the first exposure, averaged in 42 wavelength bins. We averaged the observed and model spectra over the same valid samples with equal weights. The upper coloured curves show the predicted flux density of the white dwarf and its heated regions for models A (solid) and B (dashed). The lower curves give the corresponding upper limits on the companion's flux density. These limits include a modelling tolerance of 5\% of the observed mean flux density plus $1\,\mu\mathrm{Jy}$. The vertical dashed line marks $4.60\,\mu\mathrm{m}$ in the CO fundamental band.}
\label{fig:companion-flux}
\end{figure}

Despite their shared orbital motion, CH$_4$ and CO may trace regions at different temperatures.
We averaged the ten high-pass-filtered spectra in the CO rest frame.
The CH$_4$ template matches the observed absorption across $3.82$--$4.13\,\mu\mathrm{m}$, including the troughs near $4.08$ and $4.11\,\mu\mathrm{m}$ (Fig.~\ref{fig:companion-flux}a).
The CO template reproduces features at $4.7$--$4.9\,\mu\mathrm{m}$ but leaves substantial spectral structure unexplained at longer wavelengths (Fig.~\ref{fig:companion-flux}b).
Using the POKAZATEL line list~\cite{2018MNRAS.480.2597P}, we found tentative evidence for H$_2$O absorption.
Across 50 integrations at $4.47$--$5.10\,\mu\mathrm{m}$, we measured the partial correlation between the spectra and the H$_2$O template, controlling for seven other molecular templates.
The partial correlation was 0.262 when the template moved with CO and 0.066 when it was stationary.
The correlation for the co-moving template remained positive after we subtracted each exposure's mean spectrum, but we could not independently determine the H$_2$O velocity curve.

Warm regions producing CO absorption would also contribute to the infrared continuum.
The unfiltered spectra therefore constrain the companion's temperature distribution.
The optical cyclotron emission in ZTF J0146+4914~\cite{2022MNRAS.513.3858H} may extend into the infrared, as observed in the magnetic cataclysmic variable EF Eri~\cite{2008ApJ...672..531C}.
We adopted a distance of $56.7\,\mathrm{pc}$ from the Gaia DR3 parallax~\cite{2016A&A...595A...1G,2023A&A...674A...1G} and used the mean Gaia DR4 BP/RP spectrum~\cite{2026arXiv261206191G} to model the primary (the white dwarf and its heated regions).
Reference models A and B for this binary differ in white dwarf parameters and infrared spectra, and in companion mass, age and evolutionary track (Methods).
In each wavelength bin, we subtracted the primary's predicted flux density from the observed mean.
If other sources contribute non-negative flux, the remainder sets an upper limit on the companion's flux density.
We added a modelling tolerance of 5\% of the observed mean plus $1\,\mu\mathrm{Jy}$.
Across ten exposures, 42 bins centred between $3.00$ and $5.05\,\mu\mathrm{m}$ yielded 420 upper limits per model.
At $4.60\,\mu\mathrm{m}$ in the CO fundamental band, the mean system flux density in the first exposure was $50.7\,\mu\mathrm{Jy}$.
In model A, the predicted primary flux density was $41.0\,\mu\mathrm{Jy}$ and the companion's upper limit was $13.2\,\mu\mathrm{Jy}$.
In model B, these values were $39.6$ and $14.6\,\mu\mathrm{Jy}$ (Fig.~\ref{fig:companion-flux}c).

Motivated by the day--night temperature contrast measured in another irradiated donor~\cite{2016Natur.533..366H}, we allowed for uneven heating across the companion's surface.
The adopted Sonora Flame Skimmer evolutionary tracks~\cite{2026ApJ..1008..254M} give companion radii of $0.96\,R_{\mathrm{J}}$ in A and $0.98\,R_{\mathrm{J}}$ in B.
The corresponding intrinsic effective temperatures are $548$ and $497\,\mathrm{K}$.
We modelled each surface region as a mixture of atmospheric spectra at different effective temperatures.
We allowed heat redistribution.
The total emitted power could not exceed the companion's intrinsic luminosity plus the power intercepted from the white dwarf photosphere alone.
The resulting upper limits on the companion's global effective temperature were $719\,\mathrm{K}$ in A and $673\,\mathrm{K}$ in B.
Individual regions could be hotter and contribute disproportionately to the infrared flux.
At each orbital phase, we summed the Doppler-shifted spectra of the visible regions to predict the infrared flux density and molecular absorption in all ten exposures.

\subsection*{Testing chemical equilibrium in an irradiated atmosphere}

We first tested mixtures of regions in local chemical equilibrium against the infrared flux limits without fitting the molecular features.
For each reference model, we used cloud-free Sonora Flame Skimmer spectra~\cite{2026ApJ..1008..254M} at three metallicities ($[\mathrm{M/H}]=-0.5$, $0$, $+0.5$) and four carbon-to-oxygen ratios ($\mathrm{C/O}=0.229$, $0.458$, $0.687$, $1.145$).
In each of the resulting 24 model families, we varied the surface temperature distribution within the energy budget.
No region could be cooler than the companion's intrinsic effective temperature.
We minimised the largest excess over the limits across 42 wavelength bins and ten exposures (Methods).
If the minimum, $\Delta F_{\max}$, is positive, no allowed distribution satisfies all limits.

\begin{figure}[!htbp]
\centering
\includegraphics[width=\linewidth]{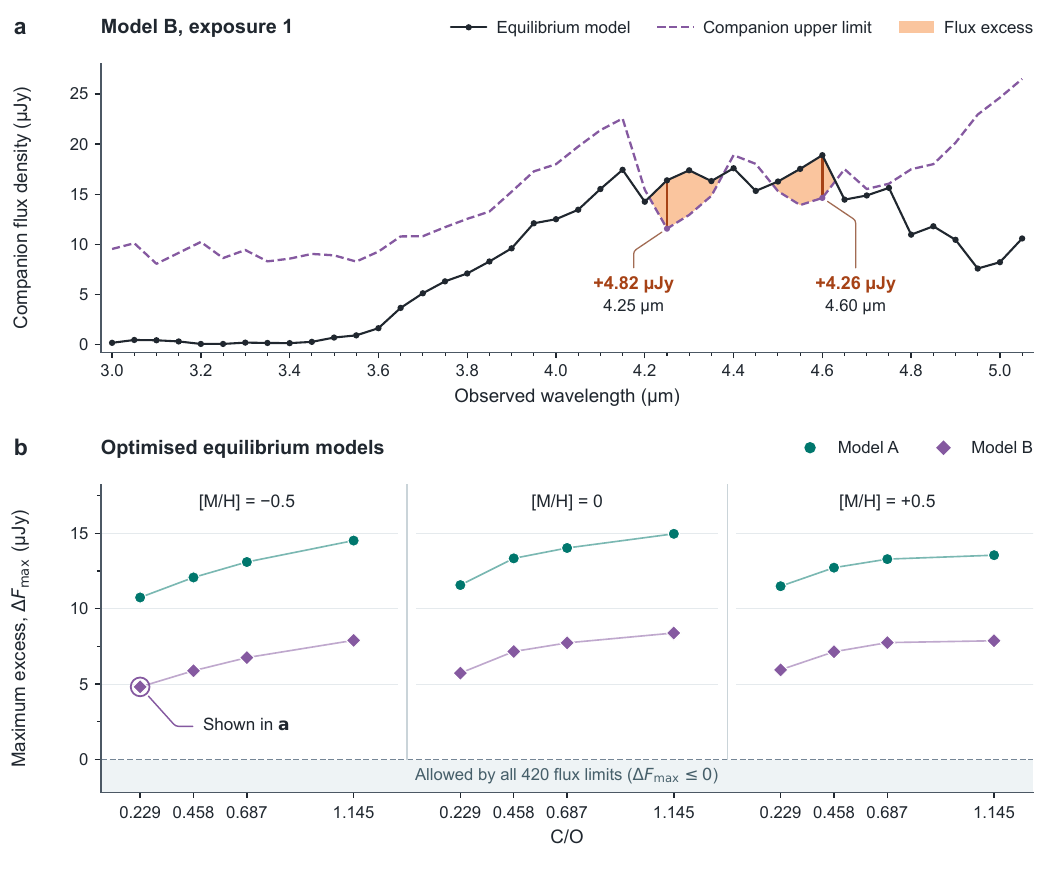}
\caption{\textbf{No equilibrium model in our grid satisfies all infrared flux limits.}
\textbf{a}, Black points show the predicted companion flux density in the first exposure for model B with $[\mathrm{M/H}]=-0.5$ and $\mathrm{C/O}=0.229$. This solution has the smallest $\Delta F_{\max}$ among the 24 equilibrium families. We optimised a single surface temperature distribution jointly across all ten exposures and 42 wavelength bins. The purple dashed line shows the upper limits for model B from Fig.~\ref{fig:companion-flux}c. Orange shading shows where the model exceeds these limits. The excess flux densities at $4.25$ and $4.60\,\mu\mathrm{m}$ are labelled.
\textbf{b}, For each equilibrium family, we varied the surface temperature distribution to minimise the largest excess above the 420 flux limits, subject to the area, temperature and energy constraints. Each point shows the resulting $\Delta F_{\max}$. Circles and diamonds denote models A and B, respectively. Lines connect points at fixed metallicity and binary configuration to guide the eye. The shaded region ($\Delta F_{\max}\leq0$) indicates where all 420 limits can be satisfied. The circled diamond corresponds to the solution shown in \textbf{a}.}
\label{fig:equilibrium-limits}
\end{figure}

For the adopted white dwarf spectra and irradiation budgets, none of the 24 equilibrium families satisfied all 420 limits.
The smallest $\Delta F_{\max}$ occurred in model B at $[\mathrm{M/H}]=-0.5$ and $\mathrm{C/O}=0.229$.
In the first exposure, predicted flux densities exceeded the limits by $4.82\,\mu\mathrm{Jy}$ at $4.25\,\mu\mathrm{m}$ and $4.26\,\mu\mathrm{Jy}$ at $4.60\,\mu\mathrm{m}$ (Fig.~\ref{fig:equilibrium-limits}a).
Across compositions, $\Delta F_{\max}$ ranged from $10.7$ to $15.0\,\mu\mathrm{Jy}$ for A and from $4.8$ to $8.4\,\mu\mathrm{Jy}$ for B (Fig.~\ref{fig:equilibrium-limits}b).
The largest excess occurred at $4.60\,\mu\mathrm{m}$ in the CO fundamental band for 22 families.
In the other two families, the maximum was at $4.25\,\mu\mathrm{m}$. Both had $[\mathrm{M/H}]=-0.5$ and $\mathrm{C/O}=0.229$.
We next asked how faint the companion could be at $4.60\,\mu\mathrm{m}$ in the first exposure.
For each family, we minimised this flux density under the area, temperature and energy constraints but imposed no flux limits.
Even the minimum predicted flux densities exceeded the limits in A ($23.5$ versus $13.2\,\mu\mathrm{Jy}$) and B ($18.9$ versus $14.6\,\mu\mathrm{Jy}$).
Under these assumptions, this single bin excludes all 24 equilibrium families.
We reduced the primary's infrared flux density uniformly, keeping the power intercepted by the companion fixed.
The minimum reductions needed to meet all 420 limits in equilibrium were approximately 25\% for A and 11\% for B.

\begin{figure}[!htbp]
\centering
\includegraphics[width=\linewidth]{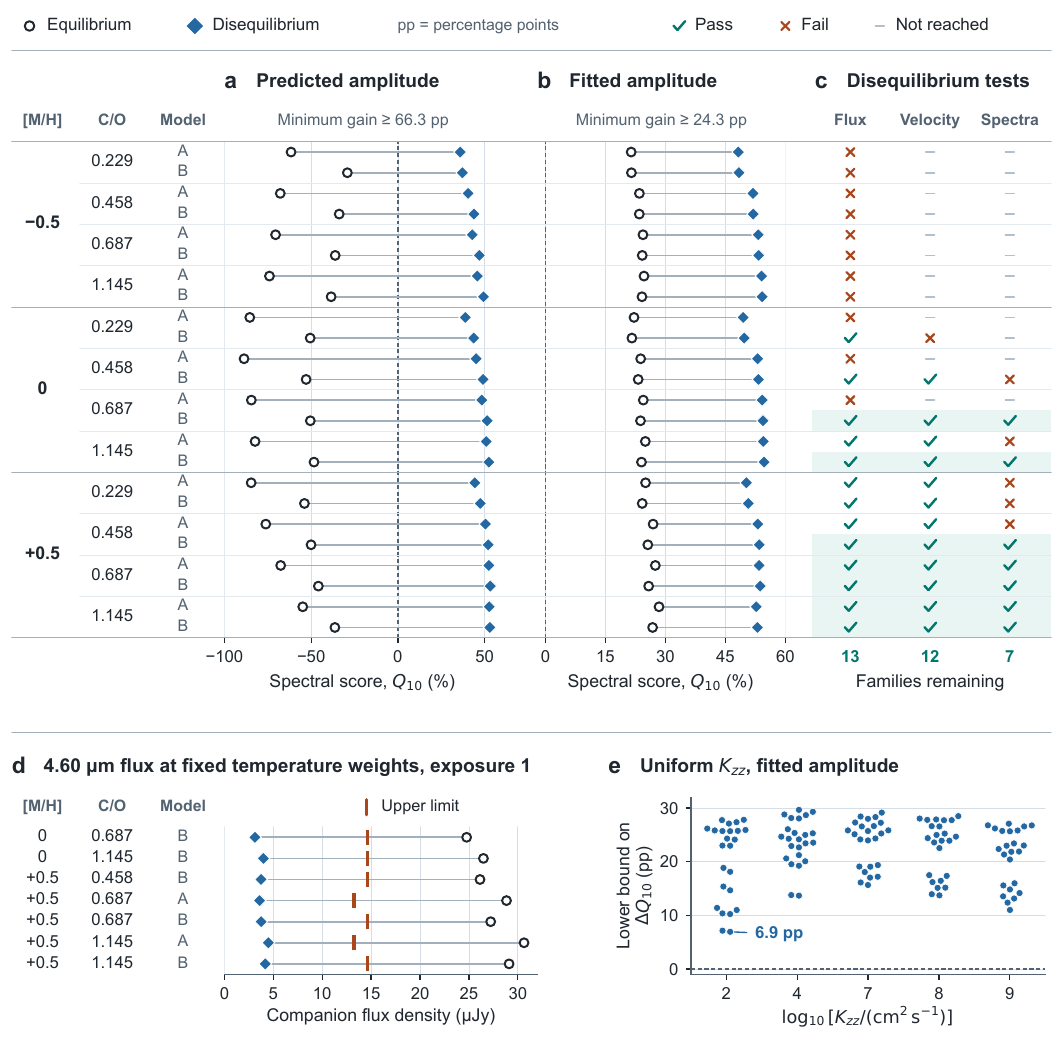}
\caption{\textbf{The CH$_4$ and CO bands favour disequilibrium in all 24 matched comparisons.}
\textbf{a,b}, Spectral scores $Q_{10}$ for equilibrium and disequilibrium models matched in binary configuration, metallicity and C/O. We used predicted amplitudes (\textbf{a}) or fitted one scale factor per model across both bands and all exposures (\textbf{b}), without flux limits or additional velocity criteria. $Q_{10}$ measures the percentage reduction in the sum of squared residuals relative to a spectrum without fine structure.
\textbf{c}, Cumulative tests of disequilibrium models at the predicted amplitudes. Shaded rows identify the seven families meeting all criteria.
\textbf{d}, Predicted companion flux density at $4.60\,\mu\mathrm{m}$ in exposure 1 before and after replacing disequilibrium spectra with equilibrium spectra at fixed temperature weights, surface gravity and composition. Orange bars indicate the upper limits.
\textbf{e}, Gain in $Q_{10}$ over equilibrium for spatially uniform $K_{zz}$, with amplitudes fitted as in \textbf{b}. Each column shows 24 matched comparisons. The annotated minima in \textbf{a}, \textbf{b} and \textbf{e} are numerical lower bounds within the model grid.}
\label{fig:matched-chemistry}
\end{figure}

Given this sensitivity to the primary's flux density, we compared molecular features alone.
We paired equilibrium and disequilibrium families by binary configuration, metallicity and C/O.
Both came from the Sonora Flame Skimmer grid, whose disequilibrium models include vertical mixing~\cite{2026ApJ..1008..254M}.
We fitted and evaluated each model on the same ten high-pass-filtered spectra without flux limits or additional velocity criteria.
We first used predicted molecular band amplitudes, then fitted one non-negative scale factor per model across both bands and all exposures.
The spectral score $Q_{10}$ measures the fractional reduction in the sum of squared residuals relative to a spectrum without fine structure.
All 24 pairs favoured disequilibrium.
The gain in $Q_{10}$ was at least 66.3 percentage points with predicted amplitudes (Fig.~\ref{fig:matched-chemistry}a) and at least 24.3 percentage points with fitted amplitudes (Fig.~\ref{fig:matched-chemistry}b).
Fitting the amplitude raised the best equilibrium score from $-29.1\%$ to $28.4\%$ and the best disequilibrium score from $53.3\%$ to $54.7\%$.

At the predicted amplitudes, a single surface model had to meet all flux, velocity and spectral criteria.
Of the 24 disequilibrium families, 13 had solutions meeting all 420 flux limits.
Applying all four velocity criteria left 12 families.
For each molecule, we compared observed and modelled values of the linearised velocity diagnostic $K_{\mathrm{lin}}$ (equation~\eqref{eq:linearised-velocity}).
We used a common zero point, then one per nod position.
The reference score thresholds were $Q_{10}\geq0.50$ for the ten exposures and $Q_{50}\geq0.20$ for their 50 integrations.
Seven families (two for A and five for B) had solutions meeting all criteria (Fig.~\ref{fig:matched-chemistry}c).
We selected one solution per family (Methods).
For the first exposure, these solutions predicted companion flux densities of $3.1$--$4.5\,\mu\mathrm{Jy}$ at $4.60\,\mu\mathrm{m}$.
We kept temperature weights, surface gravity and elemental composition fixed.
Substituting equilibrium spectra without refitting raised the predicted flux densities to $24.8$--$30.6\,\mu\mathrm{Jy}$, exceeding the limits in all seven cases (Fig.~\ref{fig:matched-chemistry}d).

Within each region, we allowed mixtures of disequilibrium spectra with different vertical eddy diffusion coefficients, $K_{zz}$.
We tested whether the spectra still favoured disequilibrium at five spatially uniform values of $K_{zz}$, fitting one amplitude per model at each value.
All 24 pairs favoured disequilibrium at every value.
Across 120 comparisons, the gain in $Q_{10}$ was at least 6.9 percentage points (Fig.~\ref{fig:matched-chemistry}e).
At the predicted amplitudes, model B with $[\mathrm{M/H}]=+0.5$ and $\mathrm{C/O}=0.687$ had solutions meeting all criteria at two uniform values, $K_{zz}=10^2$ and $10^4\,\mathrm{cm^2\,s^{-1}}$ (Methods).
Within this grid, the observations favour departures from local chemical equilibrium but do not uniquely determine the efficiency of vertical mixing.

\section*{Discussion}

The shared orbital motion of CH$_4$ and CO links methane absorption to the companion in ZTF J0146+4914 (Fig.~\ref{fig:molecular-velocities}d).
Yet the companion's contribution to the WISE W1 and W2 fluxes remains uncertain~\cite{2022MNRAS.513.3858H,2025MNRAS.540..633C}.
The molecules may trace regions at different temperatures.
In our models, infrared flux limits constrain the area of warm regions producing CO absorption.
No equilibrium mixture in our grid meets all the limits for the adopted white dwarf spectra and irradiation budgets.

For 22 of 24 equilibrium families, the largest excess above the flux limits occurred at $4.60\,\mu\mathrm{m}$ in the CO fundamental band.
In the seven selected solutions, we replaced disequilibrium spectra with equilibrium spectra at fixed temperature weights, surface gravity and elemental composition.
For the first exposure, the predicted flux density in this bin rose by factors of 6.6--8.0 (Fig.~\ref{fig:matched-chemistry}d).
In cool, hydrogen-rich layers where equilibrium favours CH$_4$ over CO~\cite{2002Icar..155..393L}, excess CO can increase the opacity at $4.5$--$4.8\,\mu\mathrm{m}$~\cite{2024ApJ...963...73M}.
Where temperature decreases outwards, higher opacity causes radiation to emerge from cooler layers, reducing the observed flux.
Enhanced CO abundances also improve fits to M-band spectra of cold brown dwarfs~\cite{2020AJ....160...63M}.
Higher CO opacity could help explain why disequilibrium models predict lower flux densities at $4.60\,\mu\mathrm{m}$.
Differences in vertical temperature profiles and other molecular opacities prevent us from isolating the effect of CO.

Vertical mixing could sustain excess CO in the photosphere~\cite{2011ApJ...738...72V,2024ApJ...963...73M}.
With one fitted amplitude per model, the spectra favour disequilibrium even for uniform $K_{zz}$ (Fig.~\ref{fig:matched-chemistry}e).
At the predicted amplitudes, two uniform $K_{zz}$ values yield solutions meeting all criteria for the same composition and binary configuration.
Within this grid, the data allow multiple mixing efficiencies without requiring spatial variations in $K_{zz}$.
The power the companion intercepts from the white dwarf photosphere is 2.0 times its intrinsic luminosity in A and 2.4 times in B.
As in hot Jupiter models, irradiation could drive winds that carry gas to the night side before reactions restore local chemical equilibrium~\cite{2014A&A...564A..73A}.
In models of cooler planets, deep vertical mixing can suppress horizontal abundance gradients~\cite{2021MNRAS.505.5603B}.
Our models allow heat redistribution but do not track horizontal chemical transport.

The white dwarf both heats the companion and contributes to the observed infrared light.
Our energy budget included the intercepted power, but the cloud-free models used for local spectra assumed no external irradiation~\cite{2026ApJ..1008..254M}.
Irradiation can alter the vertical temperature profile~\cite{2020ApJ...905..163L}.
Molecular band strengths can change with orbital phase even when inferred abundances vary little with longitude~\cite{2026ApJ..1009..177B}.
Quantifying these effects on CH$_4$ and CO absorption will require models that couple radiative heating, atmospheric structure and chemical kinetics.
The companion's flux limits depend on the assumed infrared contribution from the white dwarf and its heated regions.
Reducing this contribution without changing the intercepted power allowed some equilibrium models to meet all flux limits.
With the original flux limits and the adopted score thresholds, seven disequilibrium families had solutions meeting all criteria.
The spectral comparison omitted score thresholds, flux limits and additional velocity criteria.
It retained projected velocities and the area, temperature and energy constraints.
All 24 pairs favoured disequilibrium with one amplitude fitted per model (Fig.~\ref{fig:matched-chemistry}b).

Within our grid, the shapes and relative strengths of the CH$_4$ and CO features favour disequilibrium even when we allow temperature variations across the companion's surface.
The spectra alone cannot determine whether the companion formed as a brown dwarf or fell below the hydrogen-burning limit through mass loss~\cite{2025A&A...696A.242V}.
Phase-resolved spectroscopy of candidate period bouncers could reveal how often methane absorption follows the donor's orbit.
In systems with detectable CH$_4$ and CO, we could test how their relative band strengths vary with the donor's intrinsic temperature and irradiation from the white dwarf.

\section*{Methods}
\subsection*{JWST observations and data reduction}

We retrieved ten NIRSpec fixed-slit exposures of ZTF J0146+4914 from the Mikulski Archive for Space Telescopes (JWST programme 9294, observation 1).
The G395M/F290LP observations used the S400A1 slit and the SUBS400A1 subarray~\cite{2022A&A...661A..80J}.
The ten exposures sampled five nod positions, with two subpixel offsets in the spatial direction at each position.
Each exposure comprised five integrations with the NRSRAPID readout pattern.
Each integration contained 111 groups and lasted $172.938\,\mathrm{s}$.
We used the archived \texttt{x1d} spectra for individual exposures.
To resolve changes within exposures, we extracted a separate spectrum for each of the 50 integrations.
We processed the raw detector ramps with the Detector1 stage of the JWST calibration pipeline (\href{https://doi.org/10.5281/zenodo.21364698}{version 3.0.0})~\cite{2026zndo..21364698B}, using the CRDS calibration context \texttt{jwst\_1584.pmap}.
After masking pixels flagged as \texttt{DO\_NOT\_USE} in the \texttt{rateints} images, we fitted a cubic polynomial to the spectral trace of each exposure.
For each integration, we estimated and subtracted the background in each column using the median signal 6--16 pixels from the trace.
The \texttt{cal} products provided the wavelengths and the flat-field, path-loss and photometric corrections for a point source.
We summed the corrected flux in a five-pixel-wide aperture centred on the trace, weighting each pixel by the fraction of its area inside the aperture.

We binned the spectra for display in Fig.~\ref{fig:orbital-variations}a but calculated the median flux densities in panel b from unfiltered spectra at their native sampling.
Before filtering, we interpolated over non-finite samples and outliers.
We classified a sample as an outlier if it differed from the seven-sample running median by more than $10\,\mu\mathrm{Jy}$ for an exposure or $16\,\mu\mathrm{Jy}$ for an integration.
We isolated the fine spectral structure by subtracting a Gaussian-smoothed spectrum ($\sigma = 5$ native samples), preserving the flux-density units of the residuals.
For template-free comparisons, we also interpolated over samples with zero or negative uncertainties.
We excluded interpolated samples and their immediate neighbours from the correlations.
We paired exposures whose sequence numbers differed by four or eight.
For each pair, we calculated the Pearson correlation coefficient at integer shifts from $-12$ to $+12$ spectral samples, using only channels valid in both exposures.
Changing $\sigma$ to four or seven samples did not alter the spectral shift at peak correlation for any pair.

\subsection*{Molecular identification and orbital velocities}

We measured radial velocities independently from CO at $4.47$--$5.10\,\mu\mathrm{m}$ and CH$_4$ at $3.82$--$4.13\,\mu\mathrm{m}$.
We constructed the CO velocity template from $^{12}\mathrm{C}^{16}\mathrm{O}$ transitions in the fundamental band~\cite{2015ApJS..216...15L}, weighting the lines for an excitation temperature of $850\,\mathrm{K}$.
For CH$_4$, we used ExoMolOP cross-sections~\cite{2021A&A...646A..21C} calculated from the MM line list~\cite{2024MNRAS.528.3719Y} at $900\,\mathrm{K}$ and $1\,\mathrm{bar}$.
We took the fourth root of each cross-section to reduce the dynamic range of the line strengths.
The temperatures adopted for the templates do not constrain the companion's effective temperature.
We assigned negative values to absorption, broadened both templates to $R=1{,}000$ and applied the same high-pass filter as for the data.
For each molecule, we excluded flagged samples and their immediate neighbours, then retained channels valid in all ten exposures.
We projected each filtered spectrum onto the Doppler-shifted template at trial velocities from $-1{,}000$ to $+1{,}000\,\mathrm{km\,s^{-1}}$ in steps of $5\,\mathrm{km\,s^{-1}}$.
At each velocity, we divided the inner product of the spectrum and the shifted template by the Euclidean norm of the shifted template.
For display, we normalised each projection curve to its maximum (Fig.~\ref{fig:molecular-velocities}a,b).

We used 803 unflagged $r$-band measurements from the Zwicky Transient Facility (ZTF)~\cite{2019PASP..131a8003M} to derive the photometric ephemeris.
We required $|r-16.98|<0.30$ and uncertainties below 0.06 mag.
We added 0.01 mag in quadrature to the photometric uncertainties and searched the Lomb--Scargle periodogram for the highest peak between 10 and 13.5 cycles per day.
We refined the peak frequency by fitting a three-harmonic Fourier series with inverse-variance weights, obtaining $P=7{,}407.6854\pm0.0014\,\mathrm{s}$.
We estimated the standard error of the period from 500 bootstrap fits near the peak, resampling the data by observing night.
Photometric phase zero marks maximum brightness of the fundamental Fourier component ($T_0=\mathrm{HJD}~2460000.469944$).
We approximated the midpoint of each JWST exposure in HJD (UTC) by adding $2{,}400{,}000.5$ days to \texttt{HMIDTIME} and subtracting $69.184\,\mathrm{s}$.
For the CH$_4$ measurements within each exposure, we subtracted the exposure midpoint (\texttt{EXPMID}) from each integration midpoint (\texttt{INT\_TIMES}), both in UTC.
We added the resulting time offsets to the heliocentric midpoint of the exposure.
For each molecule $X$, we fitted the ten spectra directly with the circular-orbit model at fixed $P$,
\begin{equation}
v_X(t)=\gamma_X+K_X\sin\left[2\pi\left(\frac{t-T_0}{P}-\phi_X\right)\right],
\label{eq:radial-velocity}
\end{equation}
where $t-T_0$ is in seconds and $K_X$ is the velocity semi-amplitude.
The phase offset $\phi_X$ is in cycles, and $\gamma_X$ is the velocity zero point on the archived wavelength scale.
To account for orbital smearing, we averaged the Doppler-shifted templates at the midpoints of 25 equal subintervals per exposure.
We combined the ten filtered spectra into a single vector and arranged the corresponding model predictions in the same order in a second vector.
The best fit maximised the normalised inner product of the two vectors.
We estimated the uncertainties using a paired jackknife, omitting both exposures at each nod position in turn.
We calculated standard errors for each fitted parameter and for the difference between its CH$_4$ and CO values.
Each jackknife fit retained the original ephemeris and channel masks.

To test whether the CO velocity curve could predict the CH$_4$ velocities, we withheld the two exposures at each nod position in turn.
Each time, we used only the eight remaining spectra to select the common CO channels and refit the curve.
For each withheld spectrum, we computed the normalised inner product of the filtered data and the CH$_4$ template.
We used only channels valid in that exposure at $3.82$--$4.13\,\mu\mathrm{m}$.
We measured the CH$_4$ velocity at the highest cross-correlation peak over the full velocity grid.
For each exposure, we subtracted the predicted mean CO velocity from the measured CH$_4$ velocity.
We calculated the root-mean-square difference across all ten exposures (Fig.~\ref{fig:molecular-velocities}d).
We also compared three hypotheses for the motion of CH$_4$.
The CH$_4$ template followed CO at $v_{\rm CO}(t)$, remained stationary at $\gamma_{\rm CO}$ or moved in antiphase with CO at $2\gamma_{\rm CO}-v_{\rm CO}(t)$.
For each hypothesis, we averaged the Doppler-shifted templates over each exposure.
We fitted a single non-negative amplitude to the eight training spectra and kept it fixed when calculating the sum of squared residuals for the withheld pair.
We repeated the comparison in the $3.3\,\mu\mathrm{m}$ fundamental band ($3.19$--$3.55\,\mu\mathrm{m}$).
The fitted amplitude reached its lower bound of zero for all three hypotheses in all five trials.

To assess the contribution of CH$_4$ at $3.82$--$4.13\,\mu\mathrm{m}$, we withheld each exposure pair in turn and, for each pair, also withheld one wavelength segment at a time.
We constructed all eight templates (CH$_4$, CO, H$_2$O, CO$_2$, H$_2$S, HCN, NH$_3$ and PH$_3$) from ExoMolOP cross-sections~\cite{2021A&A...646A..21C} at $900\,\mathrm{K}$ and $1\,\mathrm{bar}$.
We followed the same procedure as for the CH$_4$ velocity template.
We divided the wavelength range $3.813$--$4.137\,\mu\mathrm{m}$ in the CO rest frame into six equal segments.
We used the predicted mean CO velocity for each exposure to assign the observed wavelength channels to these segments.
We excluded the selected segment and a buffer of $0.04\,\mu\mathrm{m}$ on each side from the eight filtered training spectra.
All templates followed the CO velocity curve fitted to the training spectra.
We compared the full model, the seven-molecule model without CH$_4$ and a CH$_4$-only model.
For each model, we fitted one amplitude per molecule by non-negative least squares.
We kept the fitted amplitudes fixed and predicted the spectrum in the selected wavelength segment for both withheld exposures.
We summed squared prediction errors over all 30 combinations of exposure pair and wavelength segment.
Adding CH$_4$ reduced the seven-molecule model's error by 44\% with the original buffer and by 40\% with a wider buffer ($0.06\,\mu\mathrm{m}$ per side).

\subsection*{Time-resolved molecular spectroscopy}

Within each exposure, we retained channels valid in all five integrations at $3.82$--$4.13\,\mu\mathrm{m}$.
As above, we projected each filtered spectrum onto the Doppler-shifted CH$_4$ template at trial velocities from $-650$ to $+650\,\mathrm{km\,s^{-1}}$ in steps of $5\,\mathrm{km\,s^{-1}}$.
For each exposure, we averaged the five projection curves and centred a $\pm275\,\mathrm{km\,s^{-1}}$ search window on the peak of the mean curve.
For each integration, the highest peak in this window gave the CH$_4$ velocity.
In all 50 integrations, this was also the highest peak over the full velocity grid.
For each withheld exposure, we subtracted the CH$_4$ velocity in the first integration from that in the last.
We compared this change with the prediction from the CO fit to the other eight spectra.
We evaluated the CO velocity and the Doppler-shifted CH$_4$ template at the midpoints of seven equal time intervals per integration.
We then averaged the velocities and templates separately.
To estimate the uncertainty in each velocity change, we divided the wavelength range into 16 contiguous blocks and resampled them with replacement 600 times.
Each bootstrap resample used the same blocks for all integrations.
We repeated the peak search within the original velocity windows for each resample.
We then calculated the 16th and 84th percentiles of the velocity changes for each exposure.
Within each withheld exposure, we subtracted the mean spectrum from the five observed spectra and the mean template from the five Doppler-shifted templates.
To test the predicted time order, we calculated the inner product of each residual spectrum with its corresponding residual template and summed the five values.
We then reversed the template order and repeated the calculation, keeping the spectra in their original order.

To test the effect of aperture size and position, we predicted CH$_4$ velocity shifts from the CO fit to all ten exposures.
Across all 50 integrations, the normalised inner product of the mean-subtracted spectra and templates ranged from 0.230 to 0.245 for apertures 3, 5 and 7 pixels wide centred on the spectral trace.
For three-pixel-wide apertures offset by $\pm4$ pixels from the trace, it ranged from 0.016 to 0.018.
For the centred five-pixel aperture, we repeated the sequence test with each exposure pair withheld in turn from the CO fit.
We tested three reductions, one without dark-current subtraction, one with flicker-noise cleaning and one with both changes.
In each of the three reductions, all ten exposures favoured the predicted time order over the reversed order.

For Fig.~\ref{fig:companion-flux}a,b, we used the CO fit to all ten exposures to Doppler-shift the CH$_4$ and CO templates at 25 equally spaced times per exposure.
Within each exposure, we averaged the shifted templates separately for each molecule.
We shifted filtered spectra and templates to the CO rest frame using each exposure's mean CO velocity.
For the common wavelength grid, we took the median wavelength of each native spectral channel across the ten exposures.
We applied the same masks to the spectra and templates and interpolated linearly between adjacent valid samples.
At each wavelength, we averaged spectra and templates separately with equal weights for all valid samples.
For display, we fitted one non-negative scale factor per averaged template by unweighted least squares over the full band.
We applied no additive offset or velocity adjustment.

To test for H$_2$O at $4.47$--$5.10\,\mu\mathrm{m}$, we analysed the 50 individual integrations with the eight ExoMolOP templates described above.
The H$_2$O template used cross-sections based on the POKAZATEL line list~\cite{2018MNRAS.480.2597P}.
For the H$_2$O analysis and atmospheric models, we expressed orbital phase $\theta$ in radians.
We set $\theta=0$ when the CO radial velocity from the fit to all ten exposures increased through $\gamma_{\rm CO}$ (barycentric MJD $61016.982067$).
We used a period of $7{,}407.685229\,\mathrm{s}$ from a joint fit to ZTF and Gaia DR4 photometry~\cite{2019PASP..131a8003M,2026arXiv261206191G}.
Within each exposure, we subtracted the mean of the five integration midpoints from each midpoint.
We added these time differences to the barycentric exposure midpoint (\texttt{BMIDTIME}).
We shifted the templates for the other seven molecules according to the CO velocity curve, $v_{\rm CO}=\gamma_{\rm CO}+K_{\rm CO}\sin\theta$.
For these calculations, we used $\gamma_{\rm CO}=-26.655\,\mathrm{km\,s^{-1}}$ and $K_{\rm CO}=373.327\,\mathrm{km\,s^{-1}}$ from the ten-exposure fit.
We averaged each Doppler-shifted template at five equally spaced times per integration.
We tested three hypotheses for the motion of H$_2$O.
The H$_2$O template moved with CO, remained stationary at $\gamma_{\rm CO}$ or moved in antiphase with CO.
Across all 50 integrations, we fitted the other seven molecular templates by linear least squares to the observed spectra and, separately, to each H$_2$O template.
For each case, the partial correlation was the normalised inner product of the residuals from the two fits.
The partial correlation was $-0.023$ for the template moving in antiphase with CO.
We repeated the co-moving and antiphase tests after subtracting the mean spectrum within each exposure, separately for the data and each template.
The partial correlation for the co-moving template decreased to 0.121.

\subsection*{White dwarf emission and companion flux limits}

To constrain the continuum underlying the CH$_4$ and CO absorption, we used the unfiltered NIRSpec spectra.
In two reference models of the binary (A and B), we estimated the emission from the white dwarf and its heated regions to set upper limits on the companion's flux density.\footnote{We considered the increase in the companion's $15\,\mu\mathrm{m}$ flux density between the first and last MIRI F1500W pointings. For each model of the white dwarf's infrared spectrum, we selected the binary configuration in our exploratory model grid that gave the largest upper limit on this increase. The 420 infrared flux limits apply only to the NIRSpec wavelength bins.}
We reconstructed the mean Gaia DR4 BP/RP spectrum~\cite{2026arXiv261206191G} using the external calibration~\cite{2026arXiv261203817M} implemented in \href{https://pypi.org/project/GaiaXPy/3.0.0/}{GaiaXPy 3.0.0}.
From $360$ to $790\,\mathrm{nm}$, we averaged $F_\nu$ in 43 bins, each $10\,\mathrm{nm}$ wide.
We smoothed the OpenWD hydrogen-atmosphere spectra~\cite{2026arXiv261200134E} to $R=50$ before binning.
The observed cyclotron harmonics suggested a magnetic field strength of $\simeq89\,\mathrm{MG}$~\cite{2021ApJ...912..125G}.
Based on this tentative estimate, we adopted a centred dipole with a $90\,\mathrm{MG}$ polar field and a magnetic axis inclined at $60^\circ$ to the line of sight.
For the white dwarf, we adopted $(T_{\rm eff},\log g)=(8{,}200\,\mathrm{K},8.328)$ in model A and $(8{,}000\,\mathrm{K},8.366)$ in model B, with $g$ in $\mathrm{cm\,s^{-2}}$.
We scaled the spectra using the distance of $56.7\,\mathrm{pc}$ derived from the Gaia DR3 parallax~\cite{2023A&A...674A...1G,2021A&A...649A...2L} and the white dwarf radii from the Montréal cooling sequences~\cite{2020ApJ...901...93B}.
We fitted two Gaussian profiles to the cyclotron features near $400$ and $600\,\mathrm{nm}$~\cite{2022MNRAS.513.3858H}.
We determined their central wavelengths and widths in a preliminary fit, then held both fixed and varied only the amplitudes.

Model A used the infrared spectrum of a purely radiative hydrogen atmosphere calculated at zero magnetic field.
For model B, we used synthetic photometry from the Montréal pure-hydrogen grid (\texttt{Table\_DA})\footnote{\url{https://www.astro.umontreal.ca/~bergeron/CoolingModels/}} in the WISE W1 and W2 bands and the Spitzer/IRAC bands at 3.6, 4.5 and $5.8\,\mu\mathrm{m}$.
At $8{,}000\,\mathrm{K}$, the grid uses DA white dwarf atmospheres~\cite{2011ApJ...730..128T} and the photometric calibration of Holberg and Bergeron~\cite{2006AJ....132.1221H}.
We represented $\log F_\nu$ as a quadratic function of $\log\lambda$.
To fit the synthetic photometry, we integrated the model spectrum over each passband and minimised the sum of squared fractional residuals.
We calculated the resulting flux density at the native NIRSpec wavelengths.
In both models, we represented heated regions by replacing part of the photospheric emission with hotter blackbody spectra.
Their weights were non-negative and summed to no more than one.
Exposure 9 had the lowest observed flux density in the $3.00\,\mu\mathrm{m}$ bin.
For this exposure and bin, we minimised the excess flux density over the unheated photosphere by varying the weights.
We required the root-mean-square fractional residual of the fit to the observed BP/RP spectrum to be at most 4\% for model A and 5\% for model B.
We used the same weights for all ten exposures.

For each unfiltered NIRSpec spectrum, we defined 42 wavelength bins, each $0.044\,\mu\mathrm{m}$ wide, with centres spaced by $0.05\,\mu\mathrm{m}$ from $3.00$ to $5.05\,\mu\mathrm{m}$.
In each bin, we averaged $F_\nu$ for the observed system and the modelled primary and companion over the same 16--25 valid native samples with equal weights.
Assuming that sources other than the primary and companion contribute non-negative flux, we set an upper limit $U_{ik}$ on the companion's mean flux density in exposure $i$ and wavelength bin $k$,
\begin{equation}
F_{\nu,\mathrm{comp},ik} \leq U_{ik} \equiv
1.05F_{\nu,\mathrm{obs},ik} - F_{\nu,\mathrm{prim},ik} + 1\,\mu\mathrm{Jy}.
\label{eq:companion-flux-limit}
\end{equation}
Here $F_{\nu,\mathrm{prim},ik}$ includes the white dwarf photosphere and its heated regions.
Each surface model had to satisfy all 420 infrared flux limits simultaneously.
The modelling tolerance of 5\% of the observed mean flux density plus $1\,\mu\mathrm{Jy}$ has no assigned statistical confidence level.
For model B, we used the photospheric flux density at the $3.00\,\mu\mathrm{m}$ bin centre only to select the weights of the heated regions.
Refitting these weights with the mean photospheric flux density in the bin changed the predicted primary flux density by less than $0.017\,\mu\mathrm{Jy}$ in every bin.
All model families tested under model B retained their original classifications.

\subsection*{Atmospheric modelling of the irradiated companion}

We adopted a companion mass of $21\,M_{\mathrm{J}}$ and an age of $2.36\,\mathrm{Gyr}$ for model A and $19\,M_{\mathrm{J}}$ and $2.67\,\mathrm{Gyr}$ for model B.
We derived the companion's radius, intrinsic effective temperature $T_{\mathrm{int}}$ and surface gravity from Sonora Flame Skimmer evolutionary tracks with disequilibrium atmospheric boundary conditions~\cite{2026ApJ..1008..254M}.
The tracks assumed $[\mathrm{M/H}]=+0.5$ for A and $0$ for B, with a C/O ratio of 2.5 times the solar value in both cases.
Within each reference model, the equilibrium and disequilibrium calculations used the same radius, intrinsic effective temperature and surface gravity.
We assumed synchronous rotation in a circular orbit inclined at $54^\circ$.
We divided the Roche equipotential surface~\cite{1971ApJ...166..605W} with the adopted volume-equivalent radius into 64 regions, each containing 16 surface elements.
We allowed heat redistribution and constrained the total emitted power by the global energy budget
\begin{equation}
\sigma\sum_j A_j\sum_\ell w_{j\ell}T_\ell^4
\leq L_{\mathrm{int}}+P_{\mathrm{irr}},
\label{eq:energy-budget}
\end{equation}
where $\sigma$ is the Stefan--Boltzmann constant, $A_j$ the area of region $j$ and $L_{\mathrm{int}}=\sigma T_{\mathrm{int}}^4\sum_j A_j$ the intrinsic luminosity.
In each region $j$, atmospheric component $\ell$ had effective temperature $T_\ell$ and weight $w_{j\ell}$. The weights were non-negative and summed to one within each region.
We integrated the incident flux from the white dwarf photosphere alone over the illuminated surface to obtain $P_{\mathrm{irr}}$.

We used cloud-free Sonora Flame Skimmer spectra computed without external irradiation~\cite{2026ApJ..1008..254M}.
We modelled each surface region as a mixture of atmospheric components with $T_\ell\geq T_{\mathrm{int}}$.
For each disequilibrium component, we allowed five values of the vertical eddy diffusion coefficient $K_{zz}$, with $\log_{10}(K_{zz}/\mathrm{cm^2\,s^{-1}})=2,4,7,8,9$.
We varied atmospheric metallicity and C/O independently of the values adopted in the evolutionary tracks. Both were uniform across the surface, and we adopted a solar C/O ratio of $0.458$.
We normalised each spectrum to match the flux of a blackbody at the same effective temperature, integrating both over $0.5$--$30\,\mu\mathrm{m}$.
To obtain the spectrum at $T_{\mathrm{int}}$, we interpolated linearly first in $\log g$ and then in $T_{\mathrm{eff}}^4$.
We included spectra at higher grid temperatures up to $2{,}400\,\mathrm{K}$.
Assuming isotropic emission, we broadened the spectra to $R=1{,}000$ and applied orbital and rotational Doppler shifts.
We then summed the spectra of the visible elements, weighting each by its projected area.
We averaged the spectra calculated at three times per integration and then averaged the five integration spectra per exposure.
In the CH$_4$ and CO bands, models and observations shared the same wavelength sampling and high-pass filter.

For each family, we used linear programming to minimise the largest excess above the flux limits under the energy constraint in equation~\eqref{eq:energy-budget},
\begin{equation}
\Delta F_{\max} =
\min_{\boldsymbol{w}}\max_{i,k}
\left[F_{\nu,\mathrm{comp},ik}(\boldsymbol{w})-U_{ik}\right],
\label{eq:max-flux-excess}
\end{equation}
where a single set of surface weights applies to all 420 limits (Fig.~\ref{fig:equilibrium-limits}a).
For each equilibrium family, we separately minimised the companion's flux density at $4.60\,\mu\mathrm{m}$ in the first exposure.
We retained the area, temperature and energy constraints but imposed no flux limits.
For each reference model, we reported the lowest flux density across the 12 compositions.
To assess how the primary affected the equilibrium test, we scaled its infrared flux density uniformly by $1-\delta$ while keeping the power intercepted by the companion fixed.
For each equilibrium family, we used linear programming to find the smallest fractional reduction $\delta\geq0$ consistent with all 420 flux limits and the area, temperature and energy constraints.
We omitted the velocity and spectral criteria.

We defined the spectral score as
\begin{equation}
Q_N(a,\boldsymbol{w}) = 1 -
\frac{\sum_{n,\lambda}\left[y_{n\lambda}-a\,m_{n\lambda}(\boldsymbol{w})\right]^2}
     {\sum_{n,\lambda} y_{n\lambda}^2},
\label{eq:spectral-score}
\end{equation}
where $y_{n\lambda}$ and $m_{n\lambda}$ are the filtered flux densities in the data and model, respectively, at wavelength $\lambda$ in spectrum $n$.
We summed unweighted squared residuals over valid channels in both bands for spectra $n=1,\ldots,N$.
The scores for the ten exposures ($N=10$) and the 50 integrations that make up those exposures ($N=50$) are not independent.
We either fixed $a=1$ or fitted a single non-negative scale factor $a$ per model across both bands and all exposures.
This factor scales only the filtered spectrum and does not measure surface coverage.

We fitted and evaluated both models in each matched pair using the same ten exposures (Fig.~\ref{fig:matched-chemistry}a,b).
We maximised $Q_{10}$ separately for fixed and fitted amplitudes.
Both fits retained the projected velocity field and the area, temperature and energy constraints but omitted the flux limits and additional velocity criteria.
At fixed amplitude, $Q_{10}$ is a concave function of the surface weights $\boldsymbol{w}$.
When fitting the amplitude, we optimised the scaled weights $a\boldsymbol{w}$ with $a\leq\|\boldsymbol{y}\|/b$.
The vector $\boldsymbol{y}$ contains the filtered observations from both bands, and $b>0$ is a lower bound on the norm of the unscaled model spectrum.
We obtained an upper bound on the equilibrium score by maximising tangent-plane approximations to $Q_{10}$ over the allowed weights.
Subtracting this upper bound from the matched disequilibrium score gave a numerical lower bound on the gain in $Q_{10}$ within the grid.
We assigned no statistical confidence level to this bound.

In the joint test ($a=1$), we first required the models to satisfy all 420 flux limits.
We then applied two velocity criteria to CO and two to CH$_4$ (Fig.~\ref{fig:matched-chemistry}c).
For each molecular template, we averaged the spectra Doppler-shifted at seven times per integration along the reference velocity curve $v=\gamma_{\rm CO}+(370\,\mathrm{km\,s^{-1}})\sin\theta$.
We used the reference semi-amplitude of $370\,\mathrm{km\,s^{-1}}$ only to linearise the velocity calculation.
The binary geometry determined the orbital and rotational Doppler shifts in the model spectra.

Let $u$ be the averaged template scaled to unit norm and $u'$ its derivative with respect to radial velocity.
We projected each filtered spectrum onto $u$ and $u'/\|u'\|^2$ to obtain $p$ and $r$, respectively.
For each time series $x$, we fitted sine and cosine terms with either a common offset or a separate offset for each nod position.
We denote the fitted sine coefficient by $H(x)$ and the average of $\sin\theta$ over each integration by $s=\langle\sin\theta\rangle$.
The linearised velocity diagnostic was
\begin{equation}
K_{\mathrm{lin}}=370\,\mathrm{km\,s^{-1}}+\frac{H(r)}{H(sp)}.
\label{eq:linearised-velocity}
\end{equation}
We required $H(sp)\geq1\,\mu\mathrm{Jy}$ for each model.
Each predicted $K_{\mathrm{lin}}$ had to match the observed value to within one standard error estimated by the paired jackknife.

The reference thresholds were $q_{10}=0.50$ and $q_{50}=0.20$.
Within each family, we minimised $\max_{N\in\{10,50\}}[\sqrt{1-Q_N}-\sqrt{1-q_N}]$ using a single set of surface weights.
A minimum of zero or less meant that both thresholds were met.
These thresholds have no calibrated false-positive rate.
For each family meeting all criteria, we selected the solution minimising this expression at the reference thresholds.
We then replaced the disequilibrium spectra with equilibrium spectra without refitting, keeping the temperature weights, surface gravity and elemental composition fixed (Fig.~\ref{fig:matched-chemistry}d).

At each of five spatially uniform $K_{zz}$ values, we reoptimised the temperature weights separately for the comparison with fitted amplitudes (Fig.~\ref{fig:matched-chemistry}e) and the joint test ($a=1$).
For model B at $[\mathrm{M/H}]=+0.5$ and $\mathrm{C/O}=0.687$, we tested whether different mixing efficiencies could satisfy the same constraints.
At each $K_{zz}$, we maximised $Q_{50}$ with $a=1$ under the flux and velocity constraints.
We then calculated $Q_{10}$ using the same surface weights.

\backmatter

\section*{Data availability}
The JWST observations are available from the Mikulski Archive for Space Telescopes under programme 9294 (target ATO J026.6489+49.2452). Observation 001 contains the NIRSpec spectra. The MIRI F1500W images used to select the reference binaries are part of observation 002.
For Gaia source 357457350520905216, DR3 provides the parallax and DR4 provides the mean BP/RP spectrum and epoch photometry.
The ZTF $r$-band light curve is available from the NASA/IPAC Infrared Science Archive under object identifier 738209100004948.
We will make the derived measurements and model comparison tables available in a public repository after publication of this article.

\section*{Code availability}
We will make our custom code for spectral extraction, analysis and plotting available in a public repository after publication of this article.

\section*{Acknowledgements}
This research used observations from JWST programme 9294 (principal investigator T.~Cunningham), data from the European Space Agency's Gaia mission processed by the Gaia Data Processing and Analysis Consortium, and observations from the Zwicky Transient Facility.

\section*{Author contributions}
Rui Li identified unusual features in the archival JWST spectra and discovered methane absorption while investigating their origin. Rui Li conceived and directed the study, established the scientific objectives, evaluated the analytical methods, interpreted the results and led the preparation and revision of the manuscript.
Liqing Chen conducted the analysis of disequilibrium chemistry in the companion's atmosphere. Liqing Chen also reviewed the input data and analysis code and used OpenAI's Codex to repeat the calculations and check the results.
Hui Li, Xu Huang, Kang Jiao and Liang Gao discussed the results and revised the manuscript.

\section*{Declaration of AI use}
The authors used OpenAI's ChatGPT and Codex to explore analytical approaches, generate and revise Python code, and carry out computational analyses under the authors' direction. We also used these tools to assist with literature searches, manuscript drafting, language editing and the preparation of plotting scripts. All scientific figures were produced programmatically from observational data and computational model outputs. The authors critically reviewed and revised the manuscript, evaluated the scientific conclusions and take full responsibility for the accuracy and integrity of the work.

\section*{Competing interests}
The authors declare no competing interests.

\end{document}